\documentclass[a4paper,12pt]{article}
\usepackage{jheppub}

\usepackage[utf8]{inputenc}
\usepackage[T1]{fontenc}
\usepackage{lmodern}
\usepackage{amsmath,amssymb,amsfonts}
\usepackage{booktabs}
\usepackage{tikz}  \usetikzlibrary{arrows.meta,calc,angles,quotes}
\usepackage{multirow}
\usepackage{graphicx}
\usepackage[table]{xcolor}
\usepackage{float}

\title{A Neutrino Mass Spectrum Pointing to Gauge--Flavor Unification}

 \author{Ibragim Alikhanov}
 \affiliation{North-Caucasus Center for Mathematical Research, North-Caucasus Federal University,\\
Stavropol 355017, Russian Federation}
\emailAdd{ialspbu@gmail.com}

\abstract{
We classify neutrino mass spectra in normal ordering that respect the standard Planck+BAO cosmological bound $\sum m_\nu < 120~\mathrm{meV}$
while satisfying root-free analogs of the Koide relation. Out of 46 combinatorially possible nontrivial realizations, we find that only 14 are phenomenologically viable. Considering the representative candidate $(m_1^2 + m_2^2 + m_3^2)/(m_2 + m_3)^2 = 2/3$, we obtain $(m_1, m_2, m_3) \simeq (16.9, 19.0, 52.9)~\mathrm{meV}$ ($\sum m_\nu \simeq 88.8~\mathrm{meV}$). We prove that this spectrum also results from  lepton mass textures recently constructed by Strumia and Saad.
Furthermore, we show that the corresponding mass vector $(m_1, m_2, m_3)^{\mathrm{T}}$ is tilted from the democratic axis by an angle of $\simeq 29.10^\circ$---remarkably close to the weak mixing angle measured at low momentum transfer---suggesting an infrared gauge--flavor boundary condition.
This condition yields the exact value $\sin^2\theta_W^{(t)} = (17 - 6\sqrt{2})/36 \simeq 0.23652$, representing the tree-level angle in the Thomson limit ($Q \to 0$). It agrees with current $^{133}\mathrm{Cs}$ atomic parity violation determinations while lying below the loop-corrected $\overline{\mathrm{MS}}(0)$ expectation by $\Delta\sin^2\theta_W \simeq 0.00221 \simeq 0.95\,(\alpha_{\mathrm{em}}/\pi)$.
Both the positive sign and the magnitude of this shift match the canonical expectation from standard electroweak radiative corrections, showing that $\sin^2\theta_W^{(t)}$ can serve as an undressed reference value at $Q = 0$. Upcoming precision parity-violating electron scattering experiments, such as MOLLER and P2, will resolve this radiative offset at the $>6\sigma$ level, while Euclid, DESI, and the Simons Observatory will test the total neutrino mass. Experimental confirmation of our predictions would provide a strong indication of physics beyond the Standard Model and offer a concrete window into the origin of flavor.}


\arxivnumber{2612.xxxxx}

\begin{document}
\maketitle
\flushbottom

\section{Introduction and Simple Combinatorial Analysis}
\label{sec:intro}
In the early 1980s, Koide discovered an intriguing empirical relation among the charged-lepton masses~\cite{Koide:1982si,Koide:1982ax,Koide:1983qe},
\begin{equation}
    Q \equiv \frac{m_e + m_\mu + m_\tau}{\left(\sqrt{m_e} + \sqrt{m_\mu} + \sqrt{m_\tau}\right)^2} = \frac{2}{3} \, ,
\label{eq:Koide_rel}    
\end{equation}
which holds remarkably well when physical pole masses are substituted, whereas radiative corrections slightly perturb this exact equality~\cite{Xing:2006vk}.
 Naturally, this finding attracted considerable attention and stimulated extensive theoretical efforts to explain its origin and extend it to other fermion sectors in the hope of constraining unknown fundamental particle masses, particularly those of neutrinos~\cite{Foot:1994yn,Fritzsch:2009sm,Koide:2006dn,Xing:2006vk,Li:2005rp,Cao:2012un,Rodejohann:2011jj,Gao:2015xnv,Rodejohann:2012jz,Hernandez:2013vya,Roy:2020vtm,Mohapatra:2006gs}. It is now well established that neutrino masses cannot satisfy this exact relation without contradicting decades of neutrino oscillation measurements~\cite{SNO:2002tuh,Super-Kamiokande:2001ljr,Super-Kamiokande:1998kpq,IceCube:2014flw, K2K:2004iot,MINOS:2008kxu,T2K:2011ypd,OPERA:2015wbl, KamLAND:2002uet,DoubleChooz:2011ymz,DayaBay:2012fng,RENO:2012mkc}, which have recently reached sub-percent precision at JUNO~\cite{JUNO:2026tap} and will be further probed by Hyper-Kamiokande~\cite{Hyper-Kamiokande:2018ofw} and DUNE~\cite{DUNE:2020lwj}. Consequently, if neutrinos obey an analogous mass regularity, it must take a modified form.

\begin{table}[t!]
\centering
\small % <-- Use \scriptsize if you want it even smaller
\setlength{\tabcolsep}{4pt} % <-- Default is 6pt; narrows horizontal spacing cleanly
\renewcommand{\arraystretch}{0.92} % <-- Slightly reduces vertical row padding
\begin{tabular}{lcccc}
\hline
Relation ($R_{A,B} = 2/3$) & $m_1$ [meV] & $m_2$ [meV] & $m_3$ [meV] & $\sum m_\nu$ [meV] \\
\hline
$m_2^2 / (m_1 + m_2)^2 = 2/3$ & $1.98$ & $8.82$ & $50.13$ & $60.93$ \\
$m_3^2 / (m_1 + m_2 + m_3)^2 = 2/3$ & $2.36$ & $8.91$ & $50.15$ & $61.42$ \\
$(m_1^2 + m_2^2) / (m_1 + m_2)^2 = 2/3$ & $2.39$ & $8.92$ & $50.15$ & $61.46$ \\
$(m_1^2 + m_3^2) / (m_1 + m_2 + m_3)^2 = 2/3$ & $2.41$ & $8.93$ & $50.15$ & $61.49$ \\
$(m_2^2 + m_3^2) / (m_1 + m_2 + m_3)^2 = 2/3$ & $3.14$ & $9.15$ & $50.19$ & $62.48$ \\
$(m_1^2 + m_2^2 + m_3^2) / (m_1 + m_2 + m_3)^2 = 2/3$ & $3.24$ & $9.19$ & $50.19$ & $62.62$ \\
$m_3^2 / (m_2 + m_3)^2 = 2/3$ & $7.46$ & $11.38$ & $50.64$ & $69.48$ \\
$(m_1^2 + m_3^2) / (m_2 + m_3)^2 = 2/3$ & $8.91$ & $12.38$ & $50.88$ & $72.18$ \\
$(m_2^2 + m_3^2) / (m_2 + m_3)^2 = 2/3$ & $10.70$ & $13.72$ & $51.22$ & $75.64$ \\
$m_3^2 / (m_1 + m_3)^2 = 2/3$ & $11.55$ & $14.40$ & $51.40$ & $77.36$ \\
$m_1^2 / m_2^2 = 2/3$ & $12.16$ & $14.89$ & $51.54$ & $78.59$ \\
$(m_1^2 + m_3^2) / (m_1 + m_3)^2 = 2/3$ & $13.93$ & $16.37$ & $51.99$ & $82.29$ \\
$(m_2^2 + m_3^2) / (m_1 + m_3)^2 = 2/3$ & $15.26$ & $17.51$ & $52.36$ & $85.14$ \\
$\boldsymbol{(m_1^2 + m_2^2 + m_3^2) / (m_2 + m_3)^2 = 2/3}$ & $\mathbf{16.94}$ & $\mathbf{19.00}$ & $\mathbf{52.88}$ & $\mathbf{88.82}$ \\
\hline
\end{tabular}
\caption{All viable normal-ordering realizations of $R_{A,B} = 2/3$ satisfying the standard cosmological bound $\sum m_\nu < 120~\mathrm{meV}$~\cite{Planck:2018vyg}. Only the central values of the predicted neutrino masses are listed, evaluated using the latest JUNO oscillation data~\cite{JUNO:2026tap}. For the corresponding $1\sigma$ intervals, see Eqs.~\eqref{eq:masses_numerical} and \eqref{eq:sum_mass_numerical}. The row highlighted in boldface represents the mass spectrum investigated in this work.}
\label{tab:no_koide_23}
\end{table}
Recently, we argued that a Koide-type relation for neutrinos should be formulated directly in terms of the masses and their squares rather than their square roots; a similar conjecture regarding neutrino mass sum rules was also explored in~\cite{Meloni:2026weh}. This proposal was motivated by the empirical $\sqrt{2}$~relation for the neutrino mass-squared splittings~\cite{Alikhanov:2026jmw}, which takes the form of a simple ratio and exhibits remarkable agreement with the latest JUNO Collaboration measurements~\cite{Alikhanov:2026bhi}.
  Integral representations of these oscillation parameters also provide an alternative perspective on their connection to the absolute neutrino masses by leveraging the rich set of theorems and properties established for definite integrals~\cite{Alikhanov:2026suu}. 

 Specifically, defining the solar-to-atmospheric mass splitting ratio $r \equiv \Delta m_{21}^2 / \Delta m_{31}^2$, the initial $207.2$~days of JUNO data~\cite{JUNO:2026tap} yield $(1 + \sqrt{r})/(1 - \sqrt{r}) = 1.4143 \pm 0.0037$, close to the predicted $\sqrt{2} \approx 1.4142$ and fully consistent with global fits~\cite{deSalas:2020pgw,Capozzi:2021fjo,Esteban:2024eli,Beccaria:2026juno,Esteban:2026nufit7,Capozzi:2026juno}.
 Owing to its symmetry and homogeneous structure, this relation admits several insightful algebraic reformulations; in particular, treating the mass-squared splittings themselves as fundamental variables casts it into a Koide-type form~\cite{Alikhanov:2026jmw}:
\begin{equation}
\frac{\Delta m_{31}^2 + \Delta m_{21}^2}{\left(\sqrt{\Delta m_{31}^2} + \sqrt{\Delta m_{21}^2}\right)^2} = \frac{3}{4} \, ,
\label{eq:m2_squared_exact}
\end{equation}
which, as noted above, operates directly on the squared neutrino masses.

This observation motivated us to search for root-free Koide-type relations in the neutrino sector of the following dimensionless form:
\begin{equation}
    R_{A,B} \equiv \frac{\sum_{i \in A} m_i^2}{\left(\sum_{j \in B} m_j\right)^2} = \frac{2}{3} \, ,
\end{equation}
where $A, B \subseteq \{1, 2, 3\}$ are non-empty subsets of the three mass eigenstates, so that the numerator and denominator need not simultaneously involve all three masses  (allowing partial sums such as $m_1 + m_2$ or $m_2^2 + m_3^2$). Combinatorially, there are $7 \times 7 = 49$ possible pairings, or $46$ non-trivial relations after excluding the three single-mass identities $m_i^2 / m_i^2 \equiv 1$. Focusing on the normal-ordering spectrum and adopting the latest JUNO data ($\Delta m_{21}^2 = 7.388 \times 10^{-5}~\mathrm{eV}^2$ and $\Delta m_{31}^2 = +2.509 \times 10^{-3}~\mathrm{eV}^2$)\footnote{This pair of values are used as inputs throughout the calculations in this article.}~\cite{JUNO:2026tap}, we find that only $14$ realizations satisfy the standard Planck+BAO cosmological upper bound $\sum m_\nu=m_1+m_2+m_3 < 120~\mathrm{meV}$~\cite{Planck:2018vyg} and remain phenomenologically viable, as summarized in Table~\ref{tab:no_koide_23}.

The idea of combining the Koide formula with the $\sqrt{2}$~relation to select allowed lepton mass textures was first proposed by Strumia~\cite{Strumia:2026aod} and subsequently developed by Saad~\cite{Saad:2026ozw}, who constructed an extensive catalog of such textures, including an $m_1 > 0$ branch.
Notably, the lightest neutrino mass highlighted in boldface in Table~\ref{tab:no_koide_23}, $m_1 \simeq 16.94~\mathrm{meV}$, sits squarely at the center of the narrow interval arising from this branch, $16.77\text{--}17.22~\mathrm{meV}$~\cite{Saad:2026ozw}.
Examining the theoretical and phenomenological consequences of this Koide-type relation in detail is therefore well motivated, and we undertake this analysis in the following section. As will be shown, the neutrino mass spectrum implied by this relation is identical to that resulting from those lepton textures.

%%%%%%%%%%%%%%%%%%%%%%%%%%%%%%%%%%%%%%%%%%%%%%%%%%%
\section{Neutrino Mass Spectrum}
%%%%%%%%%%%%%%%%%%%%%%%%%%%%%%%%%%%%%%%%%%%%%%%%%%%

Motivated by the preceding analysis, we adopt 
\begin{equation}
\frac{\;m_1^2 + m_2^2 + m_3^2\;}{(m_2 + m_3)^2} = \frac{2}{3}
\label{eq:sum_squares_identity}
\end{equation}
and investigate the theoretical and phenomenological consequences of this relation.

Combining Eqs.~\eqref{eq:m2_squared_exact} and~\eqref{eq:sum_squares_identity} immediately yields a simple linear mass sum rule\footnote{This linear neutrino mass sum rule provides a counterexample to the conjecture in~\cite{Meloni:2026weh} that the $\sqrt{2}$~relation~\cite{Alikhanov:2026jmw} is consistent only with squared neutrino mass sum rules.}:
\begin{equation}
    2m_1 + m_2 - m_3 = 0 \, ,
    \label{eq:linear_sum_rule}
\end{equation}
such that, for the exact splitting ratio $r = (\sqrt{2}-1)^4$~\cite{Alikhanov:2026jmw}, the resulting neutrino mass spectrum takes the closed algebraic form
\begin{equation}
    (m_1,\, m_2,\, m_3) = \frac{1}{\sqrt{6}}\,\bigl(\Delta m_{21}^2\,\Delta m_{31}^2\bigr)^{1/4}\bigl(2,\; 3\sqrt{2} - 2,\; 3\sqrt{2} + 2\bigr) \, .
    \label{eq:spectrum_sym}
\end{equation}
This coincides with the spectrum resulting from the $m_1 > 0$ branch of the lepton mass textures cataloged in~\cite{Saad:2026ozw}, whose shared relative singular values $(2,\, 3\sqrt{2} - 2,\, 3\sqrt{2} + 2)$ manifestly obey the sum rule~\eqref{eq:linear_sum_rule}: $2(2) + (3\sqrt{2} - 2) - (3\sqrt{2} + 2) = 0$. The neutrino masses predicted by this branch also satisfy the relation~\eqref{eq:sum_squares_identity}, which directly explains the close numerical agreement noted in Section~\ref{sec:intro}.

\newpage
From Eq.~\eqref{eq:spectrum_sym}, the lightest neutrino mass admits a compact representation purely in terms of the two measured mass-squared splittings:
\begin{equation}
    m_1 = \frac{1}{\sqrt{12}}\,\Bigl(\sqrt{\Delta m_{21}^2} + \sqrt{\Delta m_{31}^2}\Bigr) \, .
    \label{eq:m1_compact}
\end{equation}
Notably, this form closely resembles standard quantum-mechanical decompositions with weight factors. Crucially, relations presented here are not approximation, but exact identities valid for the neutrino mass spectrum under consideration; they manifestly reflect its underlying symmetry. We already pointed out the possible existence of such an algebraic structure for neutrino masses in~\cite{Alikhanov:2026jmw}. 

It is further illuminating to introduce the symmetric and antisymmetric oscillation-scale basis
\begin{equation}
    \Delta_\pm \equiv \sqrt{\Delta m_{31}^2} \pm \sqrt{\Delta m_{21}^2} \, ,
    \label{eq:delta_pm_basis}
\end{equation}
in terms of which the $\sqrt{2}$~relation~~\cite{Alikhanov:2026jmw} takes the simple linear form $\Delta_+ = \sqrt{2}\,\Delta_-$. On the  mass plane~\eqref{eq:linear_sum_rule}, the lowest mass reads $m_1 = \Delta_+\Delta_- / \bigl(2\sqrt{\Delta_+^2 + \Delta_-^2}\bigr)$, which at $\Delta_+ = \sqrt{2}\,\Delta_-$ rationalizes completely to $m_1 = \Delta_+/\sqrt{12} = \Delta_-/\sqrt{6}$. Consequently, the entire neutrino mass spectrum decomposes linearly in the $(\Delta_+, \Delta_-)$ basis as
\begin{equation}
    m_1 = \frac{1}{\sqrt{6}}\,\Delta_- \, , \qquad
    m_{2,3} = \frac{\sqrt{6}}{4}\,\Delta_+ \mp \frac{1}{\sqrt{6}}\,\Delta_- \, ,
    \label{eq:mass_decomposition_pm}
\end{equation}
showing transparently that in this symmetric representation, $\Delta_+$ parameterizes the mean heavy-pair mass $(m_2 + m_3)/2$, whereas $\Delta_-$ sets both the lowest mass $m_1$ and the heavy-pair splitting $(m_3 - m_2)/2$. 

Evaluating $m_1$ from Eq.~\eqref{eq:spectrum_sym}, and $m_2$ and $m_3$ from Eq.~\eqref{eq:mass_decomposition_pm} using the JUNO data, we obtain the numerical mass spectrum
\begin{equation}
    m_1 = 16.94 \pm 0.06~\mathrm{meV} \, , \qquad
    m_2 = 19.00 \pm 0.07~\mathrm{meV} \, , \qquad
    m_3 = 52.88 \pm 0.25~\mathrm{meV} \, ,
    \label{eq:masses_numerical}
\end{equation}
corresponding to a total neutrino mass
\begin{equation}
    \sum m_\nu = 88.82 \pm 0.36~\mathrm{meV} \, .
    \label{eq:sum_mass_numerical}
\end{equation}
Using the additive representation of $m_1$ in Eq.~\eqref{eq:m1_compact} yields identical central values with $1\sigma$ uncertainties of $\pm 0.07$, $\pm 0.07$, $\pm 0.26$, and $\pm 0.40~\mathrm{meV}$, respectively. This slight difference arises because the two algebraically equivalent forms carry different functional dependencies on the mass-squared splittings (square-root versus fourth-root scaling), thereby propagating experimental uncertainties with slightly different weights.

Let us now evaluate the standard Koide ratio. Using the exact neutrino mass ratios $m_1 / m_3 = (3\sqrt{2} - 2)/7$ and $m_2 / m_3 = (3 - \sqrt{2})^2 / 7$ yields
\begin{equation}
    Q_\nu \equiv \frac{\;m_1 + m_2 + m_3\;}{\left(\sqrt{m_1} + \sqrt{m_2} + \sqrt{m_3}\right)^2}
    = \frac{16 - 3\sqrt{2}}{\left(3 - \sqrt{2} + \sqrt{7} + \sqrt{3\sqrt{2} - 2}\right)^2}
    \simeq 0.3582 \, ,
    \label{eq:koide_neutrino}
\end{equation}
which deviates substantially from the charged-lepton value $Q = 2/3$ in Eq.~\eqref{eq:Koide_rel}, while falling close to its theoretical lower bound $Q_\nu^{\min} = 1/3$~\cite{Xing:2006vk}.
Another important quantity is the full permutation-symmetric quadratic ratio obtained by restoring the  mass $m_1$ in the denominator of Eq.~\eqref{eq:sum_squares_identity}:
\begin{equation}
    Q_{2\nu} \equiv \frac{m_1^2 + m_2^2 + m_3^2}{\left(m_1 + m_2 + m_3\right)^2} = \frac{228 - 72\sqrt{2}}{289} \simeq 0.4366 \, .
    \label{eq:Q2nu}
\end{equation}
In linear mass space $(m_1, m_2, m_3)$, $Q_{2\nu}$ determines the cone opening angle $\alpha$ relative to the democratic axis $(1, 1, 1)^{\mathrm{T}}$:
\begin{equation}
   \alpha = \arccos\!\left(\frac{1}{\sqrt{3Q_{2\nu}}}\right) = \arccos\!\left(\frac{1 + 3\sqrt{2}}{6}\right) \simeq 29.10^\circ \, .
\label{angle}
\end{equation}

Numerous other notable algebraic relations between neutrino masses follow directly from combining Eq.~\eqref{eq:sum_squares_identity} and the $\sqrt{2}$~relation~\cite{Alikhanov:2026jmw}. Deferring a broader exploration of these identities to future work, we focus here on the angle~$\alpha$.

%%%%%%%%%%%%%%%%%%%%%%%%%%%%%%%%%%%%%%%%%%%%%%%%%%%
\section{Infrared Gauge--Flavor Boundary Condition}
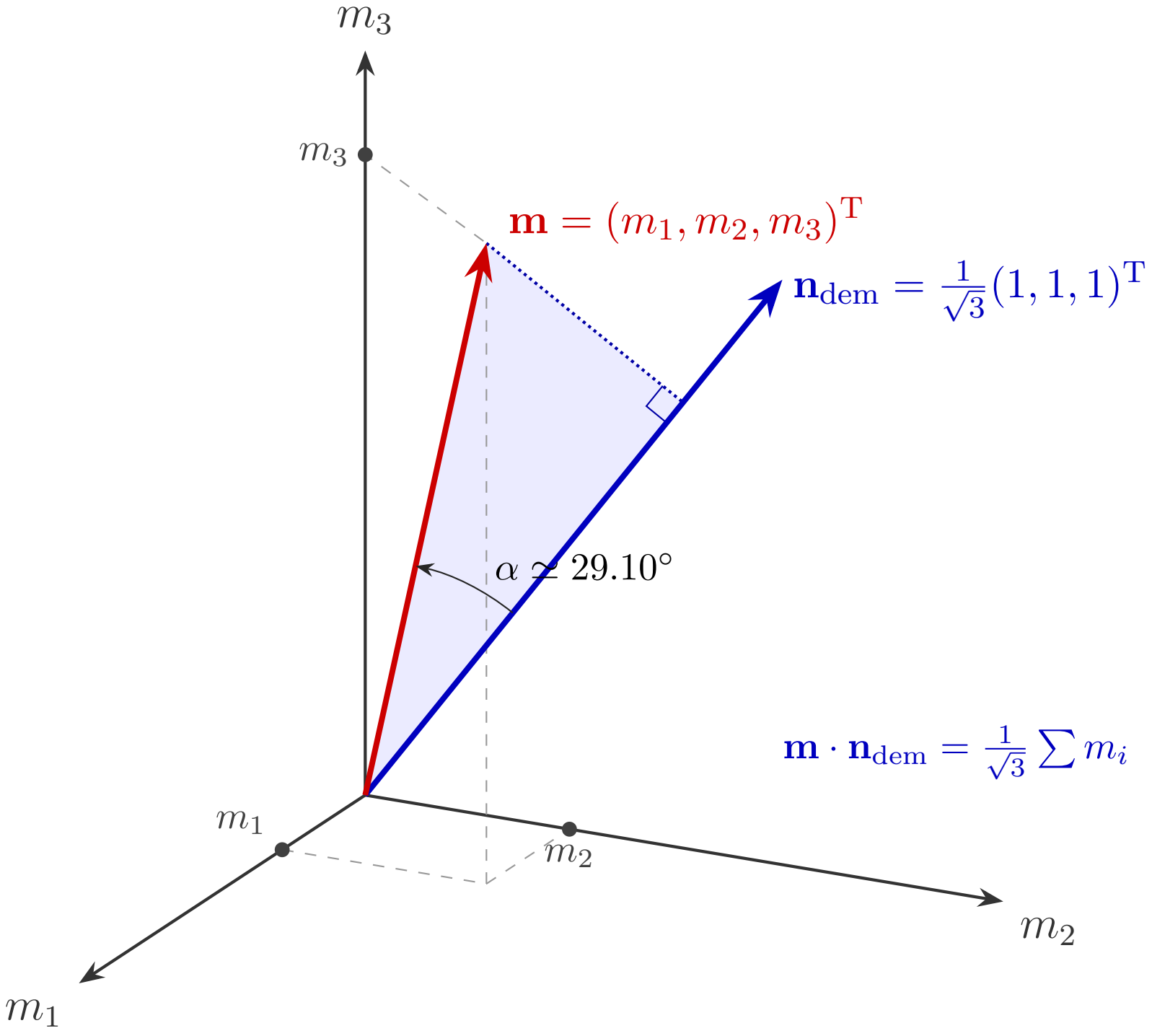
\begin{figure}[htbp]
\centering
\begin{tikzpicture}[
    scale=1.5,
    >=Stealth,
    axis/.style={->, thick, black!80},
    vec/.style={->, line width=1.5pt},
    boxline/.style={dashed, thin, black!40}
]

% Origin and well-separated 3D-to-2D coordinate axes
\coordinate (O) at (0,0);
\coordinate (X) at (-1.75,-1.15); % m1 axis (down-left)
\coordinate (Y) at (3.90,-0.65);  % m2 axis (right)
\coordinate (Z) at (0,4.55);      % m3 axis (vertical)

% Democratic axis direction u_hat = (1,1,1)/sqrt(3)
\coordinate (U) at (2.55,3.15);

% Physical mass vector m = (m1, m2, m3) proportional to (0.289, 0.324, 0.901)
\coordinate (Mx)  at ($0.29*(X)$);
\coordinate (My)  at ($0.32*(Y)$);
\coordinate (Mxy) at ($(Mx) + (My)$);
\coordinate (Mz)  at ($0.86*(Z)$);
\coordinate (M)   at ($(Mxy) + (Mz)$);

% Exact orthogonal projection of M onto democratic axis U
\coordinate (Mproj) at ($(O)!(M)!(U)$);

% Light shading of the projection right triangle (O -- Mproj -- M)
\fill[blue!8] (O) -- (Mproj) -- (M) -- cycle;

% Coordinate axes
\draw[axis] (O) -- (X) node[below left] {$m_1$};
\draw[axis] (O) -- (Y) node[below right] {$m_2$};
\draw[axis] (O) -- (Z) node[above] {$m_3$};

% Dashed coordinate box showing components (m1, m2, m3)
\draw[boxline] (Mx) -- (Mxy) -- (My);
\draw[boxline] (Mxy) -- (M) -- (Mz);
\fill[black!75] (Mx) circle (1.3pt) node[above left, font=\footnotesize] {$m_1$};
\fill[black!75] (My) circle (1.3pt) node[below, font=\footnotesize] {$m_2$};
\fill[black!75] (Mz) circle (1.3pt) node[left, font=\footnotesize] {$m_3$};

% Perpendicular drop from M to democratic axis u_hat + right-angle square
\draw[densely dotted, thick, blue!65!black] (M) -- (Mproj);
\coordinate (P1) at ($(Mproj)!0.16cm!(O)$);
\coordinate (P2) at ($(Mproj)!0.16cm!(M)$);
\coordinate (P3) at ($(P1) + (P2) - (Mproj)$);
\draw[thin, blue!65!black] (P1) -- (P3) -- (P2);

% Democratic axis vector u_hat
\draw[vec, blue!75!black] (O) -- (U)
    node[right, xshift=-2pt, yshift=-3pt, font=\small] {$\mathbf{n}_{\mathrm{dem}} = \frac{1}{\sqrt{3}}(1, 1, 1)^{\mathrm{T}}$};

% Physical neutrino mass vector m
\draw[vec, red!80!black] (O) -- (M)
    node[right, xshift=1pt, yshift=6pt, font=\small] {$\mathbf{m} = (m_1, m_2, m_3)^{\mathrm{T}}$};

% Angle arc and crisp label for alpha = 29.1 deg
\pic[draw=black!85, ->, angle radius=2.15cm] {angle = U--O--M};
\node[font=\footnotesize, inner sep=1.5pt, xshift=16pt, yshift=-27pt]
    at ($(O) + (64.5:2.25cm)$) {$\alpha \simeq29.10^\circ$};

% Projection length label along u_hat
\node[below right, font=\footnotesize, xshift=65pt, yshift=-27pt,  blue!75!black] at ($(O)!0.48!(Mproj)$)
    {$\mathbf{m}\cdot\mathbf{n}_{\mathrm{dem}} = \frac{1}{\sqrt{3}}\sum m_i$};

\end{tikzpicture}
\caption{Schematic representation of the neutrino mass vector $\mathbf{m} = (m_1, m_2, m_3)^{\mathrm{T}}$ tilted by an angle $\alpha \simeq 29.10^\circ$ from the $S_3$-invariant democratic ray spanned by $\mathbf{n}_{\mathrm{dem}} = \frac{1}{\sqrt{3}}(1, 1, 1)^{\mathrm{T}}$, along which $m_1 = m_2 = m_3$. This configuration is realized for the mass spectrum in Eq.~\eqref{eq:sum_squares_identity}.}
\label{fig:euclidean_geometry}
\end{figure}

%%%%%%%%%%%%%%%%%%%%%%%%%%%%%%%%%%%%%%%%%%%%%%%%%%%
The physical significance of the angle $\alpha$, defined in Eq.~\eqref{angle}, is transparent---it measures the misalignment of the Euclidean neutrino mass vector $\mathbf{m} = (m_1, m_2, m_3)^{\mathrm{T}}$ away from the democratic axis $(1, 1, 1)^{\mathrm{T}}$, directly quantifying how strongly spectral flavor democracy is broken in the neutrino sector, as illustrated in Figure~\ref{fig:euclidean_geometry}.
For our specific mass spectrum, the tilt angle ($\alpha \simeq 29.10^\circ$) turns out to be remarkably close to the weak mixing angle in the Thomson limit ($Q \to 0$):
\begin{equation}
\sin^2\alpha = \frac{17 - 6\sqrt{2}}{36} \simeq 0.2365 \,.
\label{eq:prediction_angle}
\end{equation}
Indeed, the precision $^{133}\mathrm{Cs}$ atomic parity-violation measurement~\cite{Wood:1997zq}, combined with the atomic-structure evaluation of~\cite{Dzuba:2012kx}, yielded
\begin{equation}
\sin^2\theta_W = 0.2367 \pm 0.0018 \,,
\label{eq:experiment_angle}
\end{equation}
agreeing with Eq.~\eqref{eq:prediction_angle} within $0.1\sigma$. Even after incorporating subsequent atomic-theory updates~\cite{PDG2026}, this value remains consistent with low-energy data within $1\sigma$ and will be decisively tested by upcoming precision experiments (see Subsection~\ref{Test}). Note that Eq.~\eqref{eq:prediction_angle} is not a numerical fit, but an exact identity fixed by the algebraic structure of the neutrino mass spectrum.

Within the Standard Model, the gauge and flavor sectors are parametrically independent, so an equality between the family-space tilt~$\alpha$ and the weak mixing angle~$\theta_W$ requires dynamics beyond the Standard Model. A natural setting for such a link is a multi-Higgs framework with spontaneously broken discrete flavor symmetry---as pioneered by Pakvasa and Sugawara~\cite{Pakvasa:1977in,Yamanaka:1981pa}---where several $SU(2)_L \times U(1)_Y$ Higgs doublets transform under an $S_3$ permutation symmetry. If the scalar quartic couplings or radiative curvature of the potential are controlled by electroweak gauge interactions---as occurs in Coleman--Weinberg radiative symmetry breaking~\cite{Coleman:1973jx} or gauge--Higgs unification---minimizing the scalar potential tilts the vacuum expectation value (VEV) vector $\mathbf{v} = (v_1, v_2, v_3)^{\mathrm{T}}$ away from the $S_3$-symmetric democratic ray $(1,1,1)^{\mathrm{T}}$ and locks the misalignment angle~$\alpha$ to the gauge couplings $g$ and~$g'$. Constructing a complete quantum-field-theoretic realization of this mechanism lies beyond the scope of the present study, but would place our qualitative picture on a rigorous footing and reveal additional testable phenomenological consequences.

Decomposing $\mathbf{v} = (v_1, v_2, v_3)^{\mathrm{T}}$ into its $S_3$-symmetric projection $\mathbf{v}_{\mathrm{sym}}$ along $(1,1,1)^{\mathrm{T}}$ and its orthogonal symmetry-breaking component~$\mathbf{v}_{\mathrm{br}}$ gives $\lVert\mathbf{v}_{\mathrm{br}}\rVert / \lVert\mathbf{v}_{\mathrm{sym}}\rVert = \tan\alpha$. Motivated by Eq.~\eqref{eq:prediction_angle}, we propose the infrared gauge--flavor boundary condition
\begin{equation}
    \left.\frac{g'}{g}\right|_{Q \to 0} = \frac{\lVert\mathbf{v}_{\mathrm{br}}\rVert}{\lVert\mathbf{v}_{\mathrm{sym}}\rVert} = \tan\alpha \, .
    \label{eq:ir_boundary_condition2}
\end{equation}
Whereas grand unified theories fix $g'/g$ through group-theoretic Clebsch--Gordan coefficients in the ultraviolet, Eq.~\eqref{eq:ir_boundary_condition2} imposes an analogous structural relation between the electroweak gauge and neutrino-mass sectors at $Q = 0$. Defining $\tan\theta_W^{(t)} \equiv (g'/g)|_{Q \to 0}$, where the superscript $(t)$ denotes the undressed tree-level boundary value, directly yields
\begin{equation}
    \theta_W^{(t)} = \alpha \, .
    \label{eq:thetaW_alpha}
\end{equation}
In geometric terms, generating our neutrino mass spectrum (with $m_i \propto v_i$) requires tilting the multi-Higgs VEV vector away from the democratic ray by an angle equal to~$\theta_W^{(t)}$. This conjecture establishes a sharp, falsifiable link between the neutrino-flavor and electroweak gauge sectors.

%%%%%%%%%%%%%%%%%%%%%%%%%%%%%%%%%%%%%%%%%%%%%%%%%%%%%%%%%%%
\subsection{Experimental Tests\label{Test}}
%%%%%%%%%%%%%%%%%%%%%%%%%%%%%%%%%%%%%%%%%%%%%%%%%%%%%%%%%%%

At the lowest accessible momentum transfer ($Q \simeq 2.4~\mathrm{MeV}$), the current PDG extraction from $^{133}\mathrm{Cs}$ atomic parity violation yields $\sin^2\hat{\theta}_W = 0.2349 \pm 0.0018$~\cite{PDG2026}, agreeing with the predicted boundary value within~$0.9\sigma$ (and lying even closer, within~$0.5\sigma$, when long-range dispersion or COHERENT $\mathrm{CsI}$ constraints are included, $\sin^2\theta_W \simeq 0.2374\text{--}0.2375$~\cite{AtzoriCorona:2023ktl,Flambaum:2026dhv}; see also~\cite{AtzoriCorona:2024rtj}). 

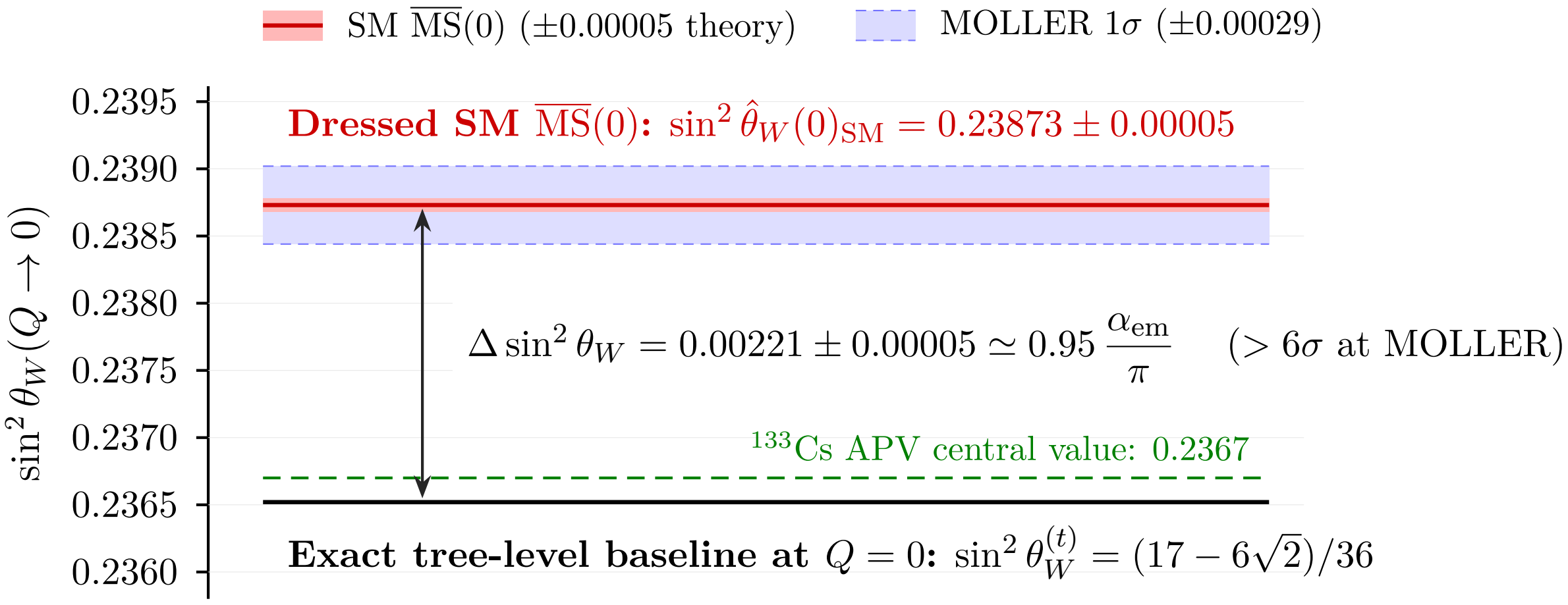
\begin{figure}[htbp]
\centering
\begin{tikzpicture}[
    >=Stealth,
    font=\small
]
    % Coordinate mapping:
    % y = 0.00 corresponds to sin^2(theta_W) = 0.2358
    % y = 5.20 corresponds to sin^2(theta_W) = 0.2396
    % Scale: 1.35 cm vertically = 0.0010 in sin^2(theta_W)
    %
    % Exact positions (updated to PDG 2026):
    %   Tree-level baseline: 0.23652  -> y = 0.9720
    %   133Cs APV central:   0.23670  -> y = 1.2150
    %   SM MS-bar(0) value:  0.23873  -> y = 3.9555
    %   SM theory error:     +-0.00005 -> dy = 0.0675  (y = 3.8880 to 4.0230)
    %   MOLLER resolution:   +-0.00029 -> dy = 0.3915  (y = 3.5640 to 4.3470)

    % --- Top Horizontal Legend (frameless) ---
    \begin{scope}[shift={(0.3, 5.45)}]
        % Item 1: SM MS-bar(0) + SM theory error
        \fill[red!28] (0.25, 0.16) rectangle (0.85, 0.46);
        \draw[red!80!black, very thick] (0.25, 0.31) -- (0.85, 0.31);
        \node[right, font=\footnotesize] at (0.95, 0.31) {SM $\overline{\mathrm{MS}}(0)$ ($\pm 0.00005$ theory)};

        % Item 2: MOLLER 1-sigma band
        \fill[blue!14] (6.20, 0.16) rectangle (6.80, 0.46);
        \draw[blue!55, densely dashed, thin] (6.20, 0.16) -- (6.80, 0.16);
        \draw[blue!55, densely dashed, thin] (6.20, 0.46) -- (6.80, 0.46);
        \node[right, font=\footnotesize] at (6.90, 0.31) {MOLLER $1\sigma$ ($\pm 0.00029$)};
    \end{scope}

    % --- Vertical Axis Only ---
    \draw[thick] (0,0) -- (0,5.15);

    % Y-axis title
    \node[rotate=90, anchor=south, font=\normalsize] at (-1.45, 2.575) {$\sin^2\theta_W(Q \to 0)$};

    % Y-axis ticks (0.2360 to 0.2395)
    \foreach \val/\y in {
        0.2360/0.270,
        0.2365/0.945,
        0.2370/1.620,
        0.2375/2.295,
        0.2380/2.970,
        0.2385/3.645,
        0.2390/4.320,
        0.2395/4.995
    } {
        \draw[thick] (-0.12,\y) -- (0,\y);
        \node[left] at (-0.16,\y) {$\val$};
        \draw[gray!18, very thin] (0,\y) -- (11.0,\y);
    }

    % --- 1. Outer Shaded Band: MOLLER 1-sigma (+-0.00029) ---
    \fill[blue!13] (0.55, 3.564) rectangle (10.65, 4.347);
    \draw[blue!55, densely dashed, thin] (0.55, 3.564) -- (10.65, 3.564);
    \draw[blue!55, densely dashed, thin] (0.55, 4.347) -- (10.65, 4.347);

    % --- 2. Inner Shaded Band: SM Theory Error (+-0.00005) ---
    \fill[red!28] (0.55, 3.888) rectangle (10.65, 4.023);

    % --- 3. Upper Level: Dressed SM MS-bar(0) (0.23873) ---
    \draw[red!80!black, very thick] (0.55, 3.956) -- (10.65, 3.956);
    \node[anchor=south west, text=red!80!black] at (0.65, 4.41)
        {\textbf{Dressed SM $\overline{\mathrm{MS}}(0)$:} $\sin^2\hat{\theta}_W(0)_{\mathrm{SM}} = 0.23873 \pm 0.00005$};

    % --- 4. Lower Level: Exact Tree-Level Baseline (0.23652) ---
    \draw[black, very thick] (0.55, 0.972) -- (10.65, 0.972);
    \node[anchor=north west, text=black] at (0.65, 0.88)
        {\textbf{Exact tree-level baseline at $Q=0$:} $\sin^2\theta_W^{(t)} = (17 - 6\sqrt{2})/36$};

    % --- 5. 133Cs APV Central Value (0.23670) ---
    \draw[green!50!black, thick, dash pattern=on 5pt off 3pt] (0.55, 1.215) -- (10.65, 1.215);
    \node[anchor=south east, text=green!50!black, font=\footnotesize] at (10.60, 1.25)
        {$^{133}\mathrm{Cs}$ APV central value: $0.2367$};

    % --- 6. Vertical Arrow & Radiative Shift Callout ---
    \draw[<->, thick, black!85] (2.15, 1.01) -- (2.15, 3.92);
    \node[fill=white, inner sep=4pt, anchor=west, align=left] at (2.45, 2.52)
        {$\Delta\sin^2\theta_W = 0.00221 \pm 0.00005 \simeq 0.95\,\dfrac{\alpha_{\mathrm{em}}}{\pi}$ \quad ($>6\sigma$ at MOLLER)};

\end{tikzpicture}
\caption{Level comparison of the weak mixing angle in the Thomson limit ($Q \to 0$). The lower solid line shows our exact tree-level prediction $\sin^2\theta_W^{(t)} \simeq 0.23652$, while the upper solid line marks the loop-dressed Standard Model $\overline{\mathrm{MS}}(0)$ calculation $\sin^2\hat{\theta}_W(0)_{\mathrm{SM}} = 0.23873 \pm 0.00005$~\cite{Erler:2017knj,Erler:2024lds,PDG2026}. The dashed green line indicates the $^{133}\mathrm{Cs}$ atomic parity violation central value $\sin^2\theta_W = 0.2367$~\cite{Wood:1997zq,Dzuba:2012kx} (uncertainties omitted for clarity). Around the upper level, the inner red-shaded band indicates the Standard Model theoretical uncertainty ($\pm 0.00005$), and the outer blue-shaded band illustrates the projected $1\sigma$ sensitivity of MOLLER ($\delta\sin^2\theta_W = \pm 0.00029$)~\cite{MOLLER:2014iki}. The vertical arrow denotes the radiative shift $\Delta\sin^2\theta_W = 0.00221 \pm 0.00005 \simeq 0.95\,(\alpha_{\mathrm{em}}/\pi)$, which MOLLER (together with P2~\cite{Becker:2018ggl}) will resolve at the $>6\sigma$ level.}
\label{fig:weak_mixing_shift}
\end{figure}

Comparing our exact tree-level value $\sin^2\theta_W^{(t)} = (17 - 6\sqrt{2})/36 \simeq 0.23652$ with the loop-dressed Standard Model $\overline{\mathrm{MS}}(0)$ calculation $\sin^2\hat{\theta}_W(0)_{\mathrm{SM}} = 0.23873 \pm 0.00005$~\cite{Erler:2017knj,Erler:2024lds,PDG2026}
 requires a radiative shift of
\begin{equation}
\Delta\sin^2\theta_W \equiv \sin^2\hat{\theta}_W(0)_{\mathrm{SM}} - \sin^2\theta_W^{(t)} = 0.00221 \pm 0.00005 \, ,
\label{eq:radiative_shift}
\end{equation}
or $\Delta\sin^2\theta_W \simeq 0.95\,(\alpha_{\mathrm{em}}/\pi)$.
Both the positive sign and the $\mathcal{O}(\alpha_{\mathrm{em}}/\pi)$ magnitude of this difference match the canonical expectation from standard electroweak radiative corrections, showing that $\sin^2\theta_W^{(t)}$ can serve as an undressed reference value at $Q = 0$. Upcoming high-precision parity-violating electron scattering experiments---MOLLER at Jefferson Lab ($\delta\sin^2\theta_W = \pm 0.00029$)~\cite{MOLLER:2014iki} and P2 at Mainz ($\delta\sin^2\theta_W = \pm 0.00033$)~\cite{Becker:2018ggl}---will resolve this radiative shift at the $>6\sigma$ level (see Figure~\ref{fig:weak_mixing_shift}). In both experiments, the measured parity-violating asymmetry $A_{\mathrm{PV}} \propto Q^2(1 - 4\sin^2\theta_W^{\mathrm{eff}})$ isolates $\gamma$--$Z^0$ interference at $Q \ll M_Z$, directly determining $\sin^2\hat{\theta}_W(0)$ once known electroweak radiative corrections are unfolded. This sub-permille experimental sensitivity makes the low-momentum-transfer running of $\sin^2\theta_W$ a focal point for high-precision radiative calculations and beyond-the-Standard-Model phenomenology.

Finally, because all three neutrino masses are fixed, our spectrum also yields sharp predictions for laboratory kinematic and neutrinoless double beta decay ($0\nu\beta\beta$) observables. Using the JUNO central values for the mixing angles ($\sin^2\theta_{12} = 0.3036$, $\sin^2\theta_{13} = 0.0220$), we obtain an effective Majorana mass $m_{\beta\beta} = \bigl\lvert\sum_i U_{ei}^2 m_i\bigr\rvert \in [4.73,\, 18.34]~\mathrm{meV}$ as the Majorana CP phases vary over $[0, 2\pi)$. This interval aligns closely with the $m_{\beta\beta} \simeq 4.07\text{--}18.67~\mathrm{meV}$ range reported in~\cite{Saad:2026ozw}, as expected given the identity of the underlying neutrino mass spectra proved above. Crucially, complete cancellation ($m_{\beta\beta} = 0$) would require $\sin^2\theta_{12} = [2 - (3\sqrt{2}+2)\tan^2\theta_{13}]/(3\sqrt{2}-2) \simeq 0.829$, which is excluded by oscillation data; consequently, $m_{\beta\beta}$ is strictly bounded away from zero, establishing a guaranteed target for ton-scale $0\nu\beta\beta$ searches such as LEGEND-1000~\cite{LEGEND:2021bnm} and nEXO~\cite{nEXO:2021ujk}. For direct kinematic $\beta$-decay searches, our predicted effective electron-neutrino mass $m_\beta \simeq 19.1~\mathrm{meV}$ lies well below both the current KATRIN upper limit ($m_\beta < 0.45~\mathrm{eV}$ at $90\%$~C.L.)~\cite{KATRIN:2024cdt} and the projected sensitivity of Project~8 ($\sim 40~\mathrm{meV}$)~\cite{Project8:2022wqh}, so any positive kinematic signal in those experiments would immediately falsify this spectrum.
 Together with cosmological probes of the total mass $\sum m_\nu$, these searches provide a stringent multi-messenger test of the framework presented here. Notably, our prediction $\sum m_\nu \simeq 88.82~\mathrm{meV}$ lies well below the benchmark Planck+BAO bound ($\sum m_\nu < 120~\mathrm{meV}$)~\cite{Planck:2018vyg} as well as recent DESI~DR2+CMB+supernova limits in dynamical dark energy ($w_0 w_a\mathrm{CDM}$) cosmologies ($\sum m_\nu < 117\text{--}163~\mathrm{meV}$ at $95\%~\mathrm{C.L.}$)~\cite{DESI:2025zgx}. While strict $\Lambda\mathrm{CDM}$ combinations of DESI~DR2 BAO and CMB lensing push the nominal $95\%$ upper limit down to $53\text{--}64~\mathrm{meV}$~\cite{DESI:2025zgx,Chebat:2025yzo}---already encroaching upon the terrestrial normal-ordering floor ($\sum m_\nu \gtrsim 59~\mathrm{meV}$)---an $88.82~\mathrm{meV}$ sum provides a sharp, testable target for upcoming Euclid~\cite{Euclid:2024imf}, DESI~\cite{DESI:2025zgx}, and Simons Observatory~\cite{SimonsObservatory:2018koc} measurements.

%%%%%%%%%%%%%%%%%%%%%%%%%%%%%%%%%%%%%%%%%%%%%%%%%%%
\section{Conclusions}
%%%%%%%%%%%%%%%%%%%%%%%%%%%%%%%%%%%%%%%%%%%%%%%%%%%
By classifying neutrino mass spectra in normal ordering that satisfy root-free Koide-type ratios equal to~$2/3$ and respect the standard Planck+BAO cosmological bound $\sum m_\nu < 120~\mathrm{meV}$, we have identified a neutrino mass relation whose resulting spectrum also arises from lepton mass textures recently constructed by Strumia and Saad.
Investigating the algebraic structure of this spectrum, we have shown that it possesses a high degree of symmetry, allowing the absolute neutrino masses to be decomposed purely into simple combinations of the measured mass-squared splittings. Consequently, the entire neutrino mass spectrum is determined by the observed oscillation parameters alone, without any adjustable inputs.
With current oscillation data from JUNO, these decompositions yield narrow $1\sigma$ intervals. In particular, the predicted lightest neutrino mass and the total mass are $m_1 = 16.94 \pm 0.06~\mathrm{meV}$ and $\sum m_\nu = 88.82 \pm 0.36~\mathrm{meV}$, respectively.

Furthermore, the corresponding mass vector $(m_1, m_2, m_3)^{\mathrm{T}}$ is tilted from the democratic axis by an angle of $\simeq 29.10^\circ$---remarkably close to the weak mixing angle measured at low momentum transfer. We have proposed a falsifiable interpretation of this angle in terms of an infrared gauge--flavor connection, which remains consistent with current PDG constraints while offering sharp targets across multiple experimental frontiers.

Adopting an infrared gauge--flavor boundary condition predicts the exact value $\sin^2\theta_W^{(t)} = (17 - 6\sqrt{2})/36 \simeq 0.23652$, representing the tree-level weak mixing angle in the Thomson limit ($Q \to 0$). It is in close agreement with $^{133}\mathrm{Cs}$ atomic parity-violation determinations, while lying below the loop-corrected $\overline{\mathrm{MS}}(0)$ expectation by $\Delta\sin^2\theta_W \simeq 0.00221 \simeq 0.95\,(\alpha_{\mathrm{em}}/\pi)$. Both the positive sign and the magnitude of this shift match the canonical expectation from standard electroweak radiative corrections, showing that $\sin^2\theta_W^{(t)}$ can serve as an undressed reference value at $Q = 0$. Upcoming precision parity-violating electron-scattering experiments, such as MOLLER and P2, will resolve this radiative shift at the $>6\sigma$ level; Euclid, DESI, and the Simons Observatory will test the predicted total mass; direct $\beta$-decay searches such as KATRIN and Project~8 will provide complementary kinematic upper limits above $m_\beta \simeq 19.1~\mathrm{meV}$; and ton-scale neutrinoless double-beta decay experiments such as LEGEND-1000 and nEXO will probe the upper portion of the corresponding Majorana effective mass range $m_{\beta\beta} \in [4.73,\, 18.34]~\mathrm{meV}$.

Interestingly, if both MOLLER and P2 were to reconfirm the earlier $^{133}\mathrm{Cs}$ APV central value ($\sin^2\hat{\theta}_W(0) \simeq 0.2367$) at their projected precisions ($\sigma_{\mathrm{comb}} \simeq \pm 0.00022$), their combined measurement would agree directly with our unshifted angle $\sin^2\theta_W^{(t)} \simeq 0.2365$ within $0.8\sigma$ while establishing a $\sim 9\sigma$ universal departure from Standard Model running, pointing to light beyond-the-Standard-Model dynamics (such as a dark $Z_d$ boson) cancelling the $\mathcal{O}(\alpha_{\mathrm{em}}/\pi)$ radiative offset across both leptonic and semileptonic neutral currents.

From a theoretical standpoint, establishing $\sin^2\theta_W^{(t)}$ as an exact infrared reference value at $Q = 0$ also enables a bottom-up calculational program. Rather than fixing the weak mixing angle empirically at the $Z$ pole and evolving it downward, one can impose $\sin^2\theta_W^{(t)}$ at $Q = 0$ and compute both its radiative dressing into the $\overline{\mathrm{MS}}(0)$ scheme and its upward renormalization-group evolution to $M_Z$ within an explicit symmetry-based completion.
 In this context, the required radiative offset $\Delta\sin^2\theta_W \simeq 0.95\,(\alpha_{\mathrm{em}}/\pi)$ serves as a clear, quantitative target for such bottom-up precision calculations.
 
A concrete realization of the proposed infrared gauge--flavor boundary condition would necessarily imply new underlying dynamics---for instance, within a Pakvasa--Sugawara multi-Higgs framework with spontaneously broken discrete or modular flavor symmetries. Consequently, experimental confirmation of our predictions---either individually or jointly---would provide a strong indication of physics beyond the Standard Model and offer a concrete window into the origin of flavor.

%%%%%%%%%%%%%%%%%%%%%%%%%%%%%%%%%%%%%%%%%%%%%%%%%%%%%%%%%%%%%
\begin{acknowledgments}
The author is indebted to E.~A. Paschos for many enlightening discussions.
\end{acknowledgments}
%%%%%%%%%%%%%%%%%%%%%%%%%%%%%%%%%%%%%%%%%%%%%%%%%%%%%%%%%%%%%%%%%

\vskip 2cm

%%%%%%%%%%%%%%%%%%%%%%%%%%%%%%%%%%%%%%%%%%%%%%%%%%%
\appendix

%%%%%%%%%%%%%%%%%%%%%%%%%%%%%%%%%%%%%%%%%%%%%%%%%%%%%%%%%%%%
%%%%%%%%%%%%%%%%%%%%%%%%%%%%%%%%%%%%%%%%%%%%%%%%%%%%%%%%%%

%%%%%%%%%%%fig2%%%%%%%%%%%%%%%%%%%%%%%%%%%%

\clearpage % Forces all pending figures to appear before this point

%%%%%%%%%%%%%%%%%%%%%%%%%%%%%%%%%%%%%%%%5
%%%%%%%%%%%%%%%%%%%%%%%%%%%%%%%%%%%
\bibliographystyle{JHEP}
\bibliography{refs}

\end{document}